\documentclass[conference]{IEEEtran}
\IEEEoverridecommandlockouts
\usepackage{amsmath,amssymb,amsfonts,amsthm,bm}
\usepackage{algorithmic}
\usepackage{textcomp}
\usepackage{makecell}
\usepackage{multirow}
\usepackage{xcolor}
\usepackage{bm}
\usepackage{amsfonts}
\usepackage{stfloats}
\usepackage{algorithm}
\usepackage{mathrsfs}
\usepackage[caption=false,font=tiny,labelfont=sf,textfont=sf]{subfig}
\usepackage{url}
\usepackage{verbatim}
\usepackage{graphicx}
\usepackage{cite}
\usepackage{lipsum}
\usepackage{cuted}
\usepackage{array}

\def\BibTeX{{\rm B\kern-.05em{\sc i\kern-.025em b}\kern-.08em
    T\kern-.1667em\lower.7ex\hbox{E}\kern-.125emX}}
\begin{document}

\title{Air-Ground Integrated ISAC Enabled By Composite Short-Packet Transmission Time Frame Structure\\
%{\footnotesize \textsuperscript{*}Note: Sub-titles are not captured for https://ieeexplore.ieee.org  and
%should not be used}
%\thanks{This work is supported by the Natural Science Foundation of Jiangsu Province (BK20240628) and the Natural Science Research Start-up Foundation of Recruiting Talents of Nanjing University of Posts and Telecommunications (NY224067).}
}

%\author{
%	\IEEEauthorblockN{Zhang San\IEEEauthorrefmark{1}, Li Si\IEEEauthorrefmark{2}, Wang Wu\IEEEauthorrefmark{1}}
%	\IEEEauthorblockA{\IEEEauthorrefmark{1}School of XXX, Nanjing University, Nanjing, China\\
%		Email: zhang@shturl.}
%%	\and
%%	\IEEEauthorblockN{Zhao Liu\IEEEauthorrefmark{2}}
%%	\IEEEauthorblockA{\IEEEauthorrefmark{2}Department of XXX, XX University, Beijing, China\\
%%		Email: zhao@shturl.}
%}

\author{\IEEEauthorblockN{ Xiaohui Li\IEEEauthorrefmark{1}\IEEEauthorrefmark{2}, Qi Zhu\IEEEauthorrefmark{1}, Yunpei Chen\IEEEauthorrefmark{3}\IEEEauthorrefmark{1}\IEEEauthorrefmark{2}, Chadi Assi\IEEEauthorrefmark{4}, Yifei Yuan\IEEEauthorrefmark{5}
	}
	\IEEEauthorblockA{\IEEEauthorrefmark{1}School of Communication and Information Engineering,\\ Nanjing University of Posts and Telecommunications, Nanjing, 210003, China \\ 
	\IEEEauthorrefmark{2}China Communications Services Consulting and Design Institute Co., Ltd., Nanjing 210019, China \\ 
	\IEEEauthorrefmark{3}School of Marine Information Engineering and the Yazhou Bay Innovation Institute, \\Hainan Tropical Ocean University, Sanya 572022, China\\
	\IEEEauthorrefmark{4}Concordia Institute for Information Systems Engineering, Concordia University, Montreal, QC H3G 1M8, Canada \\
	\IEEEauthorrefmark{5}Future Mobile Technology Lab, China Mobile Research Institute, Beijing 100053, China \\
	Email: $ \left\lbrace \text{lixiaohui, zhuqi}\right\rbrace  $@njupt.edu.cn; 18913823955@189.cn; chadi.assi@concordia.ca; yuanyifei@chinamobile.com
}
	}

\maketitle

\begin{abstract}
Networked integrated sensing and communication (ISAC) is promising to provide resource-efficient support to low-altitude communication networks (LACN). The high mobility of low-altitude aircraft (LAA) underscores the need for timely, reliable, and continuous communication services. Motivated by this demand, this paper proposes a heterogeneous cooperative ISAC mechanism, called the SR-HMBC ISAC mechanism, enabled by short-packet transmission (SPT) and assisted by a simultaneously transmitting and reflecting RIS (STAR-RIS). 
In particular, multiple ISAC base stations (BSs) cooperate to detect the LAA with the help of STAR-RIS. Then, the cooperative detection result guides timely and stable pre-handover of the LAA to the next communication-only (Comm-only) BS.
We innovatively design a flexible composite SPT time frame structure, denoted as C-SPT-MSS, containing multiple ISAC sub-frames shared by pilot and data blocks and multiple data sub-frames for pure communication.  
The air-ground integrated achievable capacity (AGI-AC) is maximized through jointly optimizing the finite blocklength resource and active and passive beamforming under the proposed C-SPT-MSS structure.
The AGI-AC maximization problem is solved by alternatively obtaining optimal variables through a series of effective optimization methods.
Simulation results demonstrate the superiority of the C-SPT-MSS-enabled SR-HMBC ISAC mechanism in achieving higher air-ground integrated communication performance while satisfying high-quality cooperative detection performance over the LAA.
\end{abstract}


\section{Introduction}
Low-altitude economy (LAE), which relies on sixth-generation (6G) communication systems and low-altitude aircraft (LAA), is emerging as a new driver of economic growth. Low-altitude communication networks (LACN)\cite{01} provide essential wireless coverage for LAA, forming the basis for supporting LAE. However, the high mobility of LAAs brings challenges in providing high-capacity, timely, continuous downlink communication services. Accurate detection of LAAs is the basis of predicting the next communication service base station (BS) that can allocate resources for the upcoming LAA, ensuring timely and continuous wireless communication access.

Integrated sensing and communication (ISAC), a key technology of 6G, promises to support resource-efficient LAA detection \cite{03
%	,TongXinXB-ISAC
} by equipping cellular mechanisms
%, such as BSs, 
with ubiquitous sensing capabilities. 
%The networked ISAC\cite{CO-ISAC-ZS3}, especially the multi-BS cooperative (MBC) ISAC,
%has been regarded as an effective solution to overcome the limited capabilities and viewpoints of single-cell ISAC.
%% by enabling network-level cooperation among BSs and devices. 
%%Multi-BS cooperative (MBC) ISAC 
%has demonstrated its superior efficiencies in overcoming the limited capabilities and viewpoints of single-cell ISAC and leveraging existing communication resources for sensing\cite{multi-node ISac2}.
The networked ISAC\cite{CO-ISAC-ZS3}, especially the multi-BS cooperative (MBC) ISAC\cite{multi-node ISac2}, has demonstrated superior efficiency in overcoming the limited capabilities of single-cell ISAC and in leveraging existing communication resources for sensing.
%Reconfigurable intelligent surfaces (RIS) as another promising 6G technology can create additional line-of-sight (LoS) links, thereby expanding the sensing and communication (S\&C) coverage of ISAC BSs.
In practice, LAAs and ground users are typically positioned on opposite sides of 
%RIS and 
BSs.
The simultaneously transmitting and reflecting reconfigurable intelligent surfaces (STAR-RIS) is capable of creating full-space air-ground radio signal coverage  for the ISAC-enabled low-altitude scenarios\cite{STAR-RIS-REFERENCE1}.
Current works \cite{STAR-RIS-Coop-ISAC1, STAR-RIS-Coop-ISAC2, OUR-STAR-RIS-Coop-ISAC} on STAR-RIS-assisted MBC (SR-MBC) ISAC mainly leverage long-packet transmission employing infinite blocklength coding.
Nevertheless, the LAA requirement for ultra-reliable low-latency communication underscores the need for short-packet transmission (SPT) using finite blocklength (FBL) coding\cite{6G-euRRLC}. 
A few studies\cite{ISAC-FBL0, ISAC-FBL1, ISAC-FBL2, ISAC-FBL5} 
%	ISAC-FBL3,, ISAC-FBL6, ISAC-FBL4, 
have established groundwork in SPT ISAC, focusing exclusively on single-cell or non-cooperative ISAC scenarios. 
Research on the SPT-enabled cooperative ISAC with the help of STAR-RIS is still in its infancy.

Most current studies on the SPT ISAC focus on fixed S\&C blocklength allocation, which rarely meets the varying S\&C performance requirements in air-ground integrated ISAC scenarios.
The dynamic allocation of S\&C blocklength has only been studied in \cite{ISAC-FBL0} and \cite{ISAC-FBL2}, where a single sub-frame is considered throughout the entire transmission block.
The SPT frame structure, comprising multiple sub-frames, is essential and practical for implementing quality-ensured SPT\cite{MULTI-SUB-FRAME2}.
In conventional works, multiple sub-frames share the same fixed time frame structure, which is composed of a fixed pilot blocklength followed by a fixed data blocklength. 
The fixed SPT (F-SPT) frame structure, similar to the static S\&C blocklength allocation, lacks the flexibility to adapt to the ever-changing S\&C performance trade-off requirements.
Therefore, it is essential to dynamically design the SPT time-frame structure from the perspectives of different sub-frames and the entire transmission block. 

Our previous work \cite {OUR-TWC-2} has designed a flexible composite SPT (C-SPT) time frame structure for the SR-MBC ISAC mechanism in the finite blocklength regime. 
The cooperative sensing was conducted only in the first dynamic sub-frame, which is shared by both the pilot blocklength for sensing and the data blocklength for communication.
%The remaining sub-frames contain no pilot blocklength for sensing, only the data blocklength for data transmission.
This C-SPT frame structure is efficient and effective for ISAC scenarios, as it can achieve satisfactory sensing performance during the first sub-frame. 
Nevertheless, it has limitations in achieving higher sensing performance that requires longer sensing blocklength. 
Furthermore, it is impractical to increase the pilot blocklength to the entire first sub-frame length, because communication performance during the first sub-frame must also be guaranteed. 
%\textcolor{red}{Namely, the trade-off between S\&C performance should be fully considered when designing the time-frame structure from the perspectives of both the sub-frame and the entire transmission period.}
Ultimately, a new SPT time-frame structure should be designed to adapt to LAA detection scenarios, which require higher sensing performance and a dynamic S\&C trade-off. 

Motivated by the above findings, this paper proposes a new C-SPT time-frame structure, named as C-SPT-MSS, containing multiple sub-frames shared by pilot and data blocks. 
In each shared sub-frame, ISAC BSs perform cooperative sensing over the LAA and simultaneously provide downlink communication to ground users with the assistance of STAR-RISs. 
%Following the shared sub-frames, ISAC BSs continue focusing on the downlink communication in each sub-frame containing only the data block.
The quality-guaranteed cooperative sensing result is further utilized to guide the communication-only (Comm-only) BS to provide timely and stable downlink communication service to the detected LAA.
The dynamic designing of C-SPT-MSS structure is jointly optimized along with the active and passive beamforming of ISAC BSs and STAR-RISs, aiming at maximizing the air-ground integrated achievable capacity (AGI-AC) of the SPT-enabled STAR-RIS-assisted heterogeneous MBC (SR-HMBC) ISAC mechanism. 

\section{System Model}
\begin{figure}[tb]
	\centering
	\includegraphics[width
		=0.99\linewidth
	%	=2.7in
	]{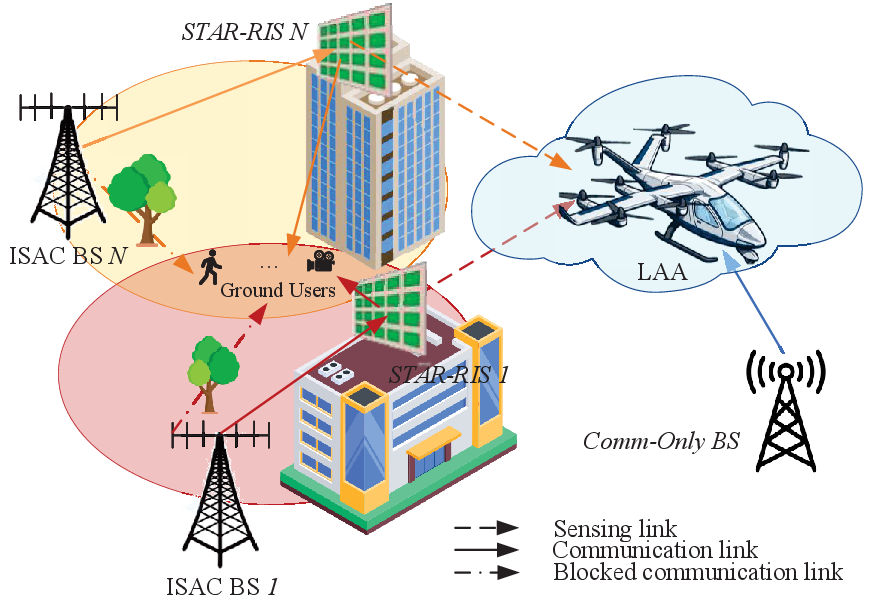}
	\caption{System model of the proposed SR-HMBC ISAC mechanism.}
	\label{model}
\end{figure}

The model of proposed mechanism consists of $N$ ISAC BSs, $N$ STAR-RISs, a Comm-only BS without sensing functionality, and a point-like LAA, as shown in Fig. \ref{model}. 
These ISAC BSs cooperate to serve $M$ ground single-antenna users while simultaneously detecting a LAA with assistance of $N$ STAR-RISs. 
The Comm-only BS serves the LAA only when the LAA is truly present and correctly detected by the ISAC BSs.
Each BS is equipped with $K$ transmitting/receiving antennas. 
Each STAR-RIS is equipped with $ L $ transmission \& reflection elements and operates on the energy splitting (ES) protocol\cite{STAR-RIS-REFERENCE1}. 
% In practice, the LAA may fall outside the coverage area of ISAC BS $n$, $ \forall n$.
% Hopefully, 
The STAR-RIS $n$ can be deployed at the coverage edge of ISAC BS $n$ to extend the sensing range by refracting the incident signal toward the LAA side. 
STAR-RIS $ n $ can also help reconstruct feasible downlink communication links between ISAC BS $ n $ and ground users by reflecting the incident signal toward the user side when the ground communication links are weak or blocked.

\begin{figure*}[tb]
	\centering
	%	\subfloat[]
	{\includegraphics[width=0.97\linewidth]{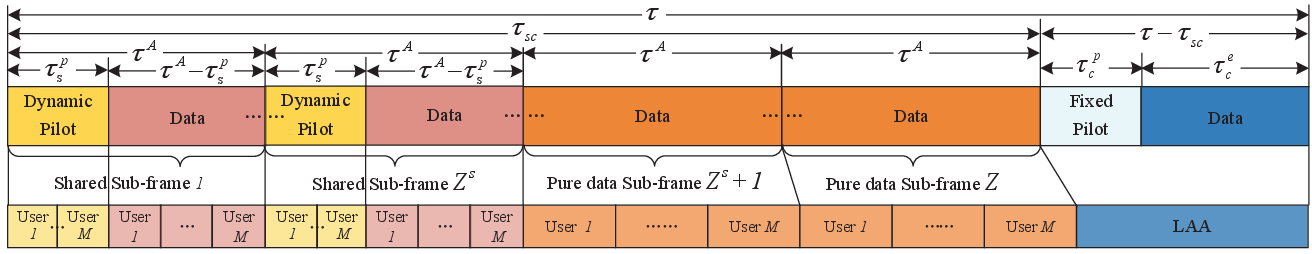}%
		\label{time-frame-model}
	}
	%	\hfil
	%	\subfloat[]{\includegraphics[width=6.5in]{paper12-TWC-fix-timeframe.eps}
	%		\label{fix-time-frame-model}
	%	}
	\caption{Our proposed C-SPT-MSS time frame structure. }
	%	\label{convergence_runningtime}
\end{figure*}

In our proposed mechanism, each ISAC BS utilizes pilot signals embedded in the SPT communication signals to detect the LAA. 
The designed C-SPT-MSS structure is detailed in Fig. 2.
%\ref{time-frame-model}. 
%including multiple shared sub-frames 
Each sub-frame has a blocklength of $\tau^A$. 
The blocklength of the entire transmission period is $ \tau $, consisting of the blocklength of the ISAC period $ \tau_{sc} $ and the blocklength of the pure communication (PC) period. 
The composite frame structure during the ISAC period includes $Z^s$ shared sub-frames and $Z-Z^s+1$ pure data sub-frames for each ISAC BS. 
In particular, each shared sub-frame contains both the pilot block and the data block for simultaneous sensing and communication.
Each pilot block, with a dynamic length of $ \tau_{s}^p $, is used for LAA detection. 
Each data block, with a length of $ \tau^A-\tau_{s}^p $, is used for downlink data transmission to $ M $ users. 
The following $ Z-Z^s+1 $ sub-frames during the ISAC period contain only data blocks for data transmission. 
The PC period consists of the pilot block with a fixed blocklength $ \tau_c^p $ and the data block with a blocklength $ \tau_c^e$.
The pilot block is used for channel state information (CSI) estimation, while the data block is used for the Comm-only BS to communicate to the LAA that is truly present and correctly detected. 
%The proposed mechanism assumes perfect frame synchronization \cite {multi-node ISac8} across ISAC BSs. Imperfect frame synchronization can be alleviated through distributed synchronization protocols based on a synchronization error model \cite{multi-node ISac5}, which will be investigated in our future work.
Ultimately, for each ISAC BS, the overall blocklength of the ISAC period is $ \tau_{sc}=Z\tau^A $, among which, the blocklength of data transmission to each user $ m$ is $ \tau_{m}=(\tau_{sc}-Z^s\tau_s^p)/M,\forall m $.

\subsection{Sensing Model}

$ N $ ISAC BSs cooperatively detect the LAA during the ISAC period. Each ISAC BS $ n $ uses the pilot signal sequence embedded in the communication precoding signal $ \mathbf{x}_n\in \mathbb{C}^{K}$ to detect the LAA with assistance of STAR-RISs.
By refracting $ \mathbf{x}_n$ to the low-altitude side, the echo signal received at ISAC BS $ n $ can be given by 
%\begin{equation}\label{S_n0}
%\begin{split}
$ \mathbf{y}_{n}=\sqrt{\alpha_n^p}\mathbf{h}_{n}\mathbf{h}_n^{\mathrm{H}}\mathbf{x}_n
%(\sqrt{\alpha_n^p}\mathbf{x}_n+\sqrt{e_{n,s}}\mathbf{x}_{n,s})
%\\
%&
+\sum_{j\neq n}^{N}\sqrt{\alpha_j^p}\mathbf{h}_{j}\mathbf{h}_{n}^{\mathrm{H}}\mathbf{x}_j
%(\sqrt{\alpha_j^p}\mathbf{x}_j+\sqrt{e_{j,s}}\mathbf{x}_{j,s})
+\mathbf{r}_n, $
%\end{split}
%\end{equation}
where 
$ \mathbf{h}_{n}=\mathbf{G}_{n}^{\mathrm{H}}\mathbf{\Theta}_n^{s}\mathbf{g}_n $, $ \forall n $. Specifically, $ \mathbf{G}_n\!\in\!\mathbb{C}^{L\times K} $ represents the channel between ISAC BS $ n $ and STAR-RIS $ n$;
%$\mathbf{h}_{j}= \mathbf{G}_{j}^{\mathrm{H}}\mathbf{\Theta}_j^{t}\mathbf{g}_j $;
$\mathbf{g}_n\in\!\mathbb{C}^{L}  $ represents the channel between STAR-RIS $ n $ and the LAA. 
$  \mathbf{\Theta}_n^{s}\!=\!\mathrm{diag}\left\lbrace \bm{\varphi}_n^s\!\right\rbrace\!\!\in\!\mathbb{C}^{L\times L} $ is the transmission coefficients (TCs) matrix of the STAR-RIS $ n $, where $\bm{\varphi}_n^s\!=\![\sqrt{\beta}_{n,1}^se^{j\theta_{n,1}^s},\cdots,\sqrt{\beta}_{n,L}^se^{j\theta_{n,L}^s}]^\mathrm{T}$; $ \sqrt{\beta}_{n,l}^s $ and $ \theta_{n,l}^s $  are transmission amplitude and phase shift of the $ l $-th element, respectively. 
$ \sqrt{\alpha_n^p} $ denotes the coefficient of the power allocated to the pilot signal sequence. 
$ \mathbf{x}_n=\mathbf{W}_n\mathbf{s}_n$ with $ \mathbf{W}_n\in\mathbb{C}^{K\times M} $ as the precoding matrix and $ \mathbf{s}_n\in\mathbb{C}^M $ satisfying $ \mathbb{E}\left[\|\mathbf{s}_{n}\|^2 \right]\!=\!1  $ as the data symbols for $ M $ users. 
%$ \mathbf{x}_{n,s}=\mathbf{W}_{n,s}\mathbf{s}_{n,s}$, $ \mathbf{W}_{n,s}\in\mathbb{C}^{K\times K} $ represents the precoding matrix, $ \mathbf{s}_{n,s}\in\mathbb{C}^K $ satisfying $ \mathbb{E}\left[\|\mathbf{s}_{n,s}\|^2 \right]=1  $ represents the sensing signal. $ \sqrt{e_{n,s}}\in\left\lbrace 0,1\right\rbrace  $ represents the enabling factor of the dedicated sensing signal. 
$ \mathbf{r}_{n}\!\sim\!\mathcal{CN}(\mathbf{0}_K,\mathbf{1}_K\sigma_{n}^2) $ is the circularly symmetric complex Gaussian (CSCG) noise with variance as $ \sigma_{n}^2 $.
%$ \mathbf{h}_{n}\!\in\!\mathbb{C}^{K\times 1} $ represents the channel between ISAC BS $ n $ and the LAA;
%The first term in Eq. \eqref{S_n0} represents the desired echo signal.
%of the ISAC BS $ n $.
The 
%second term represents 
inter-cell echo interference from other ISAC BSs can be eliminated when ISAC BSs share CSI and transmitting signals through fronthaul links\cite{multi-node ISac2}. 
%\footnote{It's worth noting that the direct interference between ISAC BSs are generally neglected due to the down-tilted transmit antennas of BSs\cite{MULTI-ISACbs-beamcoordin}.}. 
%Considering the quadruple fading of the BS-RIS-LAA-RIS-BS links, 
%Note that the desired echo signal and the echo interference from the BS-RIS-LAA-RIS-BS link are negligible, considering the quadruple fading\cite{ignore four-hop fading link}.
Therefore, $ \mathbf{y}_n $ can be rewritten as $ \mathbf{y}_{n}=\sqrt{\alpha_n^p}\mathbf{h}_{n}\mathbf{h}_n^{\mathrm{H}}\mathbf{W}_n\mathbf{s}_n$.

Based on the chi-square distribution of the sampling result over $ \mathbf{y}_n $
%$ T_e $ 
and 
%the Neyman-Pearson criterion
the central limit theorem\cite{CLT1},
%	Neyman}, 
%chi-square distribution of the test statistic
% the central limit theorem and 
% the Neyman-Pearson criterion
%Accordingly, we have $ N_s=\tau_1f_s $ as the total sampling number of the BS. 
%\cite{MOMO-radar,Energy-radar,Neyman}
%\cite{MOMO-radar,Energy-radar,Neyman} 
the detection probability $ P_n^d $  and false alarm probability $ P_n^f $ obtained at the ISAC BS $ n $ can be given as
%$ 
%=Q\left(\frac{\epsilon\!-\!\mu_1}{\sqrt{\nu_1}}\right)
%=Q\left(\frac{\epsilon\!-\!||\mathbf{B}\mathbf{W}_0||^2-||\mathbf{n}_B||^2}{\sqrt{N_s}(||\mathbf{B}\mathbf{W}_0||^2+||\mathbf{n}_B||^2)}\right), 
%\begin{equation}
%\begin{alignat}{2}\label{P_d}\!
%\begin{split}
%&
$P_n^d
%=\Pr(T_e>\epsilon|a=1)\\
%&\!
\!\!=\!\!\!Q\!\left(\! \!\frac{\epsilon_s\sqrt{\!Z^{\!s}\tau_s^pf_{\!s} }}{\alpha_n^p||\mathbf{h}_{n}\mathbf{h}_n^{\mathrm{H}}\mathbf{W}\!_n||^2+\|\mathbf{r}_n\|^2}\!-\!\!\sqrt{\!Z^{\!s}\tau_s^pf_s }\!\right),$
%\nonumber
%\end{alignat}
%\end{split}
%\end{equation}
% =Q\left(\frac{\epsilon-\mu_0}{\sqrt{\nu_0}}\right)
% =Q\left(\frac{\epsilon-||\mathbf{n}_B||^2}{\sqrt{N_s}||\mathbf{n}_B||^2} \right) 
%\begin{equation}\label{P_f}
$ P_n^f
%\!=\!\Pr(T_e>\epsilon|a=0)
\!\!=\!\!Q\!\left(\! \!\sqrt{Z^s\tau_s^pf_s }\left( \!\frac{\epsilon_s}{\|\mathbf{r}_n\|^2}\!-\!1\!\right) \!\right),  $
%\end{equation}
% $
%\end{align}
%and
%respectively, 
where  
%$ a=1 $ (or $ a=0 $) indicates the LAA being actually present (or absent).
% at the predefined location.  
$ Q(x)\!\!=\!\!\frac{1}{\sqrt{2\pi}}\int_{x}^{\infty}\!\!\exp(\frac{-t^2}{2})dt$.
%is Q-function, 
%$  \epsilon_s $  that can be derived as 
$ \epsilon_s\!\!=\!\!(\!1\!\!+\!\!Q^{\!-\!1}\!(\bar{P}_n^f)/\!\!\sqrt{\!Z^{\!s}\tau_s^pf_s}\!)\|\mathbf{r}_{n}\!\|^2$ is the detection threshold that can be obtained by a given target false alarm probability $\bar{P}^f_n$.  Then, $ P^d_n $ can be rewritten as $ P_n^d\!\!=\!Q\!\left(\!\!\frac{Q^{\!-1}(\bar{P}_n^f)+\sqrt{\!Z^{\!s}\!\tau_s^p\!f_s}}{\alpha_n^p||\mathbf{h}_{n}\mathbf{h}_n^{\mathrm{H}}\mathbf{W}\!_n||^2/\|\mathbf{r}_n\|^2+1}\! -\!\sqrt{\!Z^{\!s}\tau_s^p\!f_s}\!\right)  $. 
%given $ \bar{P}^f_n $.
%Let $ P_{1}} $ and $ P_{\mathrm{J_0}}=1-P_{\mathrm{J_1}} $ denote the probabilities of TC $ J $ being actually present or absent, respectively. 
%To be specific, $ P_f $ represents the probability of that BS wrongly detects the presence of TC $ J $ when TC $ J $ is truly absent. $ P_d $ represents the probability of that BS correctly detects the presence of TC $ J $.
Utilizing the OR fusion method\cite{OUR-TWC-2}, the cooperative detection probability and cooperative false alarm probability can be obtained as
%\begin{equation}\label{PD}
$ P^D\!=\!1\!-\!\prod_{n=1}^N\left( 1\!-\!P^d_n\right)  $
%\end{equation}
and
%\begin{equation}\label{PF}
%$ \bar{P}^F=1-\prod_{n=1}^N\left( 1-\bar{P}^f_n\right). $
$ P^F\!=\!1-\prod_{n=1}^N\left( 1\!-\!P^f_n\right) $, respectively.

\subsection{Communication Model}
%	The communication over the entire transmission block can be detailed 
\subsubsection{During the ISAC Period}
% $ M $ ground users are 
% Since ISAC BSs share transmitting signals with each other, the inter-cell interference from 
The signal received at user $ \forall m $ served by $ N $ STAR-RIS-assisted ISAC BSs, is given by 
%\begin{equation}\label{S_mn0}
%\begin{split}
%\sqrt{\frac{\alpha_n^d}{M}}
$ y_{m}\!\!=\!\!\sum_{n=\!1}^{N}\!\!\sqrt{\!\frac{\alpha_{\!n}^d}{M}}\mathbf{f}_{n\!,m}^{\mathrm{H}}\!\mathbf{\Theta}_{n}^{c}\!\mathbf{G}_{n}\mathbf{x}_{n,m}\!+\!\sum_{n=\!1}^{N}\!\sum_{i\neq m}^{M}\!\!\sqrt{\!\frac{\alpha_{\!n}^d}{M}}\mathbf{f}_{n,m}^{\mathrm{H}}\!\mathbf{\Theta}_{n}^{c}\!\mathbf{G}_{n}\mathbf{x}_{n,i} +r_{\!m}, $
%\\
%&=\mathbf{f}_{m_n}^{\mathrm{H}}\mathbf{\Theta}_n^{t}\mathbf{G}_{n}\mathbf{w}_{m_n}s_{m_n}\!+\!\sum_{i\neq m_n}^{M_n}\mathbf{f}_{m_n}^{\mathrm{H}}\mathbf{\Theta}_n^{t}\mathbf{G}_{n}\mathbf{w}_{i}s_{i}+r_{m_n},
%\end{split}
%\end{equation}
where 
%$ \mathbf{G}_n $ represents the same channel between ISAC BS $ n $ and STAR-RIS $ n$, as in the $ \mathbf{h}_n $ in Eq. \eqref{S_n0}. 
$ \sqrt{\alpha_n^d}\!=\!\sqrt{1-\alpha_n^p} $ denotes the coefficient of the power allocated to the data transmitted by ISAC BS $n$; $ \sqrt{\alpha_n^d/M} $ is the power allocation coefficient for the data transmitted by ISAC BS $n$ to each user.
%\footnote{ \textcolor{red}{
%}
%}  
$\mathbf{f}_{n,m}\!\in\!\mathbb{C}^L$ is the channel between STAR-RIS $ n $ and user $ m $.
%\footnote{Discussion: Due to the passive property of RIS, it's hard to perfectly obtain the CSI of $ \mathbf{f}_{n,m} $ in practice. According to the minimum mean square error (MSE) channel estimation error model\cite{OUR-TWC}, $ \mathbf{f}_{n,m}$ can be rewritten as $ \mathbf{f}_{n,m}=La_{n,m}\left( \hat{\mathbf{f}}_{n,m}+\mathbf{e}_{n,m}\right)  $. $ La_{n,m} $ represents the large-scale pass loss coefficient; $ \mathbf{e}_{n,m} $ denotes the estimation error vector in which each element follows complex Gaussian distribution with mean zero and variance $ \sigma_e^2 $; $ \hat{\mathbf{f}}_{n,m} $ denotes the estimated Rayleigh fading coefficient that follows $ \mathcal{CN}\left(\mathbf{0}_L,\mathbf{1}_L(1-\sigma_e^2)\right) $. Then, according to Eqs. \eqref{C-SINR} and \eqref{rate_m}, the SINR and the SPT achievable data rate of of user $ m $ with imperfect CSI during the ISAC period can be given as $ \hat{\gamma}_m(\left\lbrace \hat{\mathbf{f}}_{n,m}, \forall n, \forall m\right\rbrace ) $ and $ \hat{R}_{m}=\log_2(1+\hat{\gamma}_{m}) $. 
%			Ultimately, the sum achievable capacity of $ M $ users and the LAA with imperfect CSI is obtained as $ \hat{O}_{cap}\!=\hat{O}_{sc}+O_{tg}\!=\!\sum_{m=1}^{M}\!\tau_m\hat{R}_{m}+O_{tg} $.}.  
$  \mathbf{\Theta}_n^{c}\!\!=\!\!\mathrm{diag}\left\lbrace\bm{\varphi}_n^c\right\rbrace\!\!\in\!\!\mathbb{C}^{L\times L} $ denotes the reflection coefficients (RCs) matrix of STAR-RIS $ n $, wherein $  \bm{\varphi}_n^c\!=\![\sqrt{\beta}_{n,1}^ce^{j\theta_{n,1}^c},\cdots\!,\sqrt{\beta}_{n,L}^ce^{j\theta_{n,L}^c}]^\mathrm{T}$; $ \sqrt{\beta}_{n,l}^c $ and $ \theta_{n,l}^c, \forall l\!\in\!\left\lbrace1,\cdots\!,L \right\rbrace  $ represent the reflection amplitude and phase shift of the $ l $-th element of STAR-RIS $ n $, respectively. 
According to the energy spiting (ES) protocol, we have $ \beta_{n,l}^s\!+\!\beta_{n,l}^c=1, \forall n, \forall l $. 
$ \mathbf{x}_{n,m}\!=\!\mathbf{w}_{n,m}s_{n,m}
% \in\mathbb{C}^{K\times1}
$ is the transmission signal of ISAC BS $ n $ to the user $ m $ wherein $ s_{n,m} $ is the $ m $-th column of $ \mathbf{s}_n$ and represents the transmission symbol to user $ m $.
$ \mathbf{w}_{n,m}\!\in\!\mathbb{C}^{K} $ is the $ m- $th column of $ \mathbf{W}_n $ and represents the transmission beamforming of $ s_{n,m} $. 
$ r_{m}\!\sim\!\mathcal{CN}(0,\sigma_{m}^2) $ is the CSCG noise with variance $ \sigma_{m}^2 $ at the user $ m$.
%The first term in Eq. \eqref{S_mn0} is the desired communication signal and the second term is the intra-cell interference from the other users served by $ N $ ISAC BSs.
%\textcolor{red}{In this paper, we consider that users served by each ISAC BS locate at the centre of the cell and thus experience negligible interference from 
%transmission signals of 
%the other ISAC BSs in different cells. }
%As a result,  $ y_{m_n} $ received at the user $ m_n $ can be rewritten as 
%\begin{equation}\label{S_mn1}
%\begin{split}
%y_{m_n}=&\mathbf{f}_{m_n}^{\mathrm{H}}\mathbf{\Theta}_n^{t}\mathbf{G}_{n}\mathbf{w}_{m_n}s_{m_n}\\
%&+\sum_{i\neq m_n}^{M_n}\mathbf{f}_{m_n}^{\mathrm{H}}\mathbf{\Theta}_n^{t}\mathbf{G}_{n}\mathbf{w}_{i}s_{i}\!+\sum_{j\neq n}^{N}\mathbf{f}_{j,m_n}^{\mathrm{H}}\mathbf{\Theta}_{j}^{t}\mathbf{G}_{j}\mathbf{X}_{j}\\
%&+\!r_{m_n}.
%\end{split}
%\end{equation}
The communication signal-to-interference-and-noise ratio (SINR) $ \gamma_{m} $ of user $ m $ can be given as
%\begin{equation}\label{C-SINR}
%\begin{split}
$ \gamma_{m}\!\!=\!\!\frac{\sum_{n=1}^{N}\alpha_n^d\left|\mathbf{f}_{n,m}^{\mathrm{H}}\mathbf{\Theta}_n^{c}\mathbf{G}_{n}\!\mathbf{w}\!_{n,m} \right|^2}{\!\sum_{n=1}^{N}\!\sum_{i\neq m}^{M}\!\!\alpha_n^d\!\left| \mathbf{f}_{n,m}^{\mathrm{H}}\!\mathbf{\Theta}_n^{c}\mathbf{G}_{n}\mathbf{w}_{\!n,i}\right| ^2\!+\!M\sigma^2_{m}}. $
%\end{split}
%\end{equation}
%where $ I_m=\sum_{n=1}^{N}\!\sum_{i\neq m}^{M}\alpha_n^d\left| \mathbf{f}_{n,m}^{\mathrm{H}}\!\mathbf{\Theta}_n^{c}\mathbf{G}_{n}\mathbf{w}_{n,i}\right| ^2\!+Me_{n,s}\left\|  \mathbf{f}_{n,m}^{\mathrm{H}}\!\mathbf{\Theta}_n^{c}\!\mathbf{G}_{n}\mathbf{W}_{n,s}\right\| ^2 $. 
%represents the interference signal of user $ m $.
%where $ \sigma_{m_n}^I=\sum_{i\neq m_n}^{M_n}\left| \mathbf{f}_{m_n}^{\mathrm{H}}\mathbf{\Theta}_n^{(t)}\mathbf{G}_{n}\mathbf{w}_{i}\right| ^2+\sum_{j\neq n}^{N}\left\| \mathbf{f}_{j,m_n}^{\mathrm{H}}\mathbf{\Theta}_{j}^{t}\mathbf{G}_{j}\mathbf{W}_{j}\right\| ^2 $.
The achievable data rate of user $ \forall m $ within the FBL regime is closely approximated as\cite{FBL2} 
%FBL1,
%\begin{equation}\label{rate_m}
$ R_{m}\!\!=\!\!\log_2(1\!+\gamma_m)\!-\!\sqrt{\!\frac{\!\nu(\!\gamma_m\!)}{\tau_m}}Q^{\!-\!1}\!(\!\epsilon_c\!), $
%\end{equation}
where $ \tau_m\!\!=\!\!(\tau_{sc}\!\!-\!\!Z^{s}\tau_s^p)/M$  is data blocklength, $ \epsilon_c $ is error probability. $ \nu(\gamma_m)=\frac{2\gamma_m}{1+\gamma_m}\log_2^2(e) $ is the channel dispersion. Ultimately, the sum achievable capacity of $ M $ users is 
%\begin{equation}\label{capacity_m}
%$ 
$ C_{sc}\!=\!\sum_{m=1}^{M}\!\tau_mR_{m} $.
%}
%=\!\!\!\sum_{m=1}^{M}\!\!\tau_m\!\log_2(1\!+\gamma_m)\!-\!\sqrt{\!\tau_m\nu(\!\gamma_m\!)}Q^{-\!1}\!(\epsilon_c).
%$
%\end{equation}
%}

\subsubsection {During the PC  Period}
When the LAA is truly present and correctly detected by $ N $ ISAC BSs, its received signal from the Comm-only BS is given by 
%\begin{equation}\label{S_T}
%\begin{split}
$ y_{e}\!=\!\mathbf{h}_{e}^{\mathrm{H}}\mathbf{x}_e\!+\!r_{e}, $
%\end{split}
%\end{equation}
where $ \mathbf{h}_{e}\!\in\!\mathbb{C}^K $ is the channel between Comm-only BS and the LAA. $ \mathbf{x}_e\!\!=\!\!\mathbf{w}_{e}s_e $ wherein $ \mathbf{w}_{e}\!\!\in\!\!\mathbb{C}^K $ is the beamforming of the transmission symbol $ s_e $. 
$ r_{e}\!\!\sim\!\!\mathcal{CN}(0,\sigma_{e}^2)  $ is the CSCG noise at the LAA. 
The communication signal-to-noise-ratio (SNR) of the LAA is  $ \gamma_e\!\!=\!\!|\mathbf{h}_{e}^{\mathrm{H}}\mathbf{w}_{e}|^2\!/\!\sigma_{e}^2 $
and its achievable rate with data blocklength $ \tau_c^d $ is approximated by
%\begin{equation}\label{rate_T}
$ R_{e}\!=\!\log_2(1\!\!+\!\!\gamma_e)\!\!-\!\!\sqrt{\!\frac{\nu(\gamma_e)}{\tau_c^d}}Q^{\!-1}\!(\!\epsilon_c\!), $
%\end{equation}
where  $ \nu(\gamma_e)\!\!=\!\!\frac{2\gamma_e}{1+\gamma_e}\log_2^2(e) $ is the channel dispersion.
Since $ R_{e}$ is meaningful only when the LAA is truly present and correctly detected, its achievable capacity is given by
%\begin{equation}\label{O_Tg}
$ C_{e}\!=P^DP^1\tau_c^eR_{e}, $
%\end{equation}
where $ P^1 $ is the probability of the LAA being truly present.
Overall, the AGI-AC $ C_{O}$ of $ M $ ground users and the LAA 
%within FBL regime 
is obtained as 
$ C_{O}=C_{sc}+C_{e} $.
%}

\section{Air-Ground Integrated Achievable Capacity Maximization Within Finite blocklength Regime}

\subsection{Problem Statement}
This paper aims to maximize the AGI-AC $ C_{O}$ of the proposed SR-HMBC ISAC mechanism considering the C-SPT-MSS time frame structure.
The number of shared sub-frames $ Z^s $ and the pilot blocklength allocation strategy $ \tau^p_s $ are optimally designed jointly with the active and passive beamforming $ \mathbf{W}_n $, $ \left\lbrace \mathbf{\Theta}_n^c\right\rbrace,\left\lbrace \mathbf{\Theta}_n^s\right\rbrace $ of ISAC BSs and STAR-RIS.
%The practical condition of the pilot signal used for sensing is fully considered, along with the constraints of cooperative sensing performance and maximum transmission power.
%Note that the power allocation coefficients $ \sqrt{\alpha_n^d} $ and $ \sqrt{\alpha_n^p} $ should be optimally designed to ensure that the power of each pilot symbol exceeds that of each data symbol, which is the essential condition for pilot signals used for sensing
%. The optimization of the power allocation coefficient 
%and has been fully studied in our previous work \cite{OUR-TWC-2}. Building on this, this paper focuses on jointly optimizing the time and spatial resources of the SPT-enabled SR-HMBC ISAC mechanism based on the newly designed C-SPT-MSS frame structure. 
The AGI-AC maximization problem is formulated as
%\footnote{This paper evaluates the upper-bound performance of the proposed SRH MBC ISAC mechanism. Thus the optimization problem is formulated considering perfect CSI condition. The formulation and solution method of SAC maximization problem under the imperfect CSI condition is further discussed in Appendix B.} 
%\textcolor{red}{
\begin{alignat}{2}
\left( \mathbf{P0}\right): &\max_{Z^s,\tau_s^p,\left\lbrace \mathbf{W}_n\right\rbrace,\left\lbrace \mathbf{\Theta}_n^c\right\rbrace,\left\lbrace \mathbf{\Theta}_n^s\right\rbrace} \quad C_{O}
%\left( \left\lbrace \mathbf{W}_n \right\rbrace,\left\lbrace\mathbf{\Theta}_n^r \right\rbrace\right)  
\label{p0}\\
\mbox{s.t.}\quad 
&C1: 1\le Z^s \le Z,\nonumber\\
%&C2: q_n^pQ_{sum}^p+q_n^dQ_{sum}^d=\left\| \mathbf{W}_n\right\| ^2,\forall n,\nonumber\\
%=\alpha_n^p\left\| \mathbf{W}_n\right\| ^2,\forall n,\nonumber\\
%&C3:q_n^dQ_{sum}^d=\alpha_n^d\left\| \mathbf{W}_n\right\| ^2,\forall n,\nonumber\\
&C2: \tau_{s,min}^p<\tau_s^p<\tau^A-\tau_{d,min}, 
%&\tag{\ref{p0}{b}}\label{p0b}
\nonumber\\
%&C2: \gamma^C_{m_n}
%%\left( \left\lbrace\mathbf{W}_n\right\rbrace, \left\lbrace \mathbf{\Theta}_n^t\right\rbrace \right)
% \ge\bar{\gamma}_C, \forall m_n,\forall n
%% &\tag{\ref{p0}{a}}\label{p0a}
%\\
& C3: \left\| \mathbf{W}_n\right\| ^2
%+e_{n,s}\left\| \mathbf{W}_{n,s}\right\| ^2
\le p_{tmax},\forall n\nonumber\\
&C4: \bar{P}^D\le P^{D},\nonumber\\
&C5: \beta_{n,l}^c+\beta_{n,l}^s=1, \beta_{n,l}^v\in\left[  0,1\right],\forall n, \forall l, \forall v\in\left\lbrace c,s\right\rbrace
%&\tag{\ref{p0}{c}}\label{p0c}
\nonumber\\
&C6:  \theta_{n,l}^v\in\left(0,2\pi\right],\forall v\in\left\lbrace c,s\right\rbrace
%\forall v\in\left\lbrace t,r\right\rbrace 
\nonumber,
%&\tag{\ref{p0}{d}}\label{p0d}
\end{alignat}
where 
%$ q_n^pQ_{sum}^p=\alpha_n^p\left\| \mathbf{W}_n\right\| ^2 $, $ q_n^dQ_{sum}^d=\alpha_n^d\left\| \mathbf{W}_n\right\| ^2,\forall n $, and  $ \alpha_n^p+\alpha_n^d=1  $. 
$ \tau_{s,min}^p $ is the minimal pilot blocklength; $ \tau_{d,min} $ is the minimal data blocklength of each user.
%$ Q_{sum} ^p$ and $ Q_{sum} ^d$ represent the total number of pilot symbols and the total number of data symbols of each ISAC BS, respectively.
$ p_{tmax} $ is the maximal transmission power of each ISAC BS and  $ \bar{P}^D $ is the lower bound of cooperative sensing performance. 

\subsection{Problem Solving}

We first use the alternating optimization (AO) method to decouple the non-convex, multi-constrained problem $ \mathbf{P0} $ and then alternately optimize the variables.
%	$\left\lbrace \mathbf{W}_n\right\rbrace $,  $ \left\lbrace \mathbf{\Theta}_n^r\right\rbrace $, and $ \left\lbrace \mathbf{\Theta}_n^t\right\rbrace $. 
%The flow digram of the overall problem solving procedure is presented in Fig. \ref{optim-model}.
\subsubsection{Optimization of $ Z^s $ and $\tau_s^p $}
%\textcolor{red}{
Given $ \left\lbrace\! \mathbf{W}_n\!\right\rbrace,\left\lbrace\! \mathbf{\Theta}_n^c\!\right\rbrace$, and $\left\lbrace\! \mathbf{\Theta}_n^s\!\right\rbrace $, the optimization of $ Z^s $ and $ \tau_s^p $  in $ \mathbf{P0} $ can be recast as
\begin{alignat}{2}\label{p1}
\left( \mathbf{P1}\right): \max_{Z^s, \tau_s^p} \quad  &
\tilde{C}_{O}^\tau
%\\
%&=
\!=\!-\frac{Z^s\tau_s^p}{M}c_{1,1}\!-\!\sqrt{\!\frac{\tau_{sc}\!\!-\!Z^s\tau_s^p}{M}}c_{1,2}\!\nonumber\\
-&c_{1,3}\prod_{n=1}^{N=1}\left( 1-Q(c_{1,4}\sqrt{Z^s\tau_s^pf_s})\right) 
%\nonumber
%\left( \left\lbrace \mathbf{W}_n \right\rbrace,\left\lbrace\mathbf{\Theta}_n^r \right\rbrace\right)  
%\nonumber
\\
\mbox{s.t.}\quad 
&C1, C2,\nonumber
%:0<\tau_s^p<\tau^A,\nonumber\\
%&
%C6: \bar{P}^D\le P^{D},\nonumber
\end{alignat}
where 
%\begin{equation}\label{opt_t}
%\begin{split}
%\!\tilde{O}_{cap}^{\tau}\!=\!\frac{\tau_{sc}\!-\!\tau_s^p}{M}const_1\!\!-\!\!\sqrt{\!\frac{(\tau_{sc}\!-\!\tau_s^p)}{M}}const_2\!\!+\!P^D\!const_3,
%\end{split}
%\end{equation}                        \!
$ c_{1,1}\!=\!\sum_{m=1}^{M}\!\log_2(1\!+\!\gamma_m) $, $ c_{1,2}\!=\!\sum_{m=1}^{M}\sqrt{\nu(\!\gamma_m\!)}Q^{\!-1}\!(\epsilon_c) $, $ c_{1,3}\!=\!P^1\tau_c^eR_e$, and $c_{1,4}=\! \frac{\epsilon_s}{\alpha_n^p||\mathbf{h}_{n}\mathbf{h}_n^{\mathrm{H}}\mathbf{W}\!_n||^2+\|\mathbf{r}_n\|^2}\!-\!1  $ are constant terms when $ \left\lbrace \mathbf{W}_n\right\rbrace$, $\left\lbrace \mathbf{\Theta}_n^c\right\rbrace,\left\lbrace \mathbf{\Theta}_n^s\right\rbrace $ are fixed. 
Since $ Z^s$ and $\tau_s^p $ are always coupled in the product form, to simplify $ \mathbf{P1} $, we define $\tau^p\triangleq Z^s\tau_s^p  $. 
The optimal $ \tau^{p\ast} $ can be numerically obtained using the one-dimensional search method\cite{OUR-TWC-2}, since $\tilde{C}_{O}^\tau$ is continuously differentiable over $ \tau^p $ and the constraints $ C1 $ and $ C2 $ create a bounded feasible region for $ \tau_s^p $. 
After obtaining $ \tau^{p\ast} $, the optimal $ Z^{s\ast}$ and $\tau_s^{p\ast}  $ can be obtained by solving the Karush-Kuhn-Tucker (KKT) conditions. 

\subsubsection{Optimization of $\left\lbrace \!\mathbf{W}\!_{n} \!\right\rbrace $, $ \left\lbrace\!\mathbf{\Theta}_n^v\!\right\rbrace $, $ v\!\in\!\left\lbrace \!c,s\!\right\rbrace $}
%\textcolor{red}{
%	\textit{\textbf{Proposition 3:}} 
Given $ Z^s $ and $ \tau_s^p $, the optimization of $\left\lbrace \!\mathbf{W}\!_{n} \!\right\rbrace $, $ \left\lbrace\!\mathbf{\Theta}_n^v\!\right\rbrace $, 
%	$ v\!\in\!\left\lbrace \!c,s\!\right\rbrace $ 
in $ \mathbf{P0} $ can be recast as
\begin{alignat}{2}\label{p2}
\left( \mathbf{P2}\right): \!\!&\max_{\left\lbrace\mathbf{W}_{n}\right\rbrace, \left\lbrace \mathbf{\Theta}_n^v\right\rbrace, \mathbf{u}_n}\! \tilde{C}_{O}^{bm}\\
=&\!\!\sum_{m=1}^{M}\!\!2u_{n,m}\!\sqrt{\!\sum_{n=1}^{N}\!\!E_m^{(\!t\!-\!1\!)}\!\alpha_n^d\!\left|\mathbf{f}_{n,m}^{\mathrm{H}}\!\mathbf{\Theta}_n^{c}\!\mathbf{G}_{n}\!\mathbf{w}\!_{n,m}\right|^2}\nonumber\\
-&\!\!\sum_{m=1}^{M}\!\!\!u_{n,m}^2\!\left( \sum_{n=1}^{N}\!\sum_{i\neq m}^{M}\!\!\alpha_n^d\!\left| \mathbf{f}_{n,m}^{\mathrm{H}}\!\mathbf{\Theta}_n^{c}\!\mathbf{G}_{n}\!\mathbf{w}_{n,i}\right| ^2\!\!\!+\!\!M\sigma^2_{m}
%\sum_{n=1}^{N}\sum_{i\neq m}^{M}\!\!\alpha_n^d\mathbf{w}_{\!n,i}^{\mathrm{H}}\bm{\Omega}_{n,m}^c\!\mathbf{w}_{\!n,i}\!+\!\!M\sigma_m^2
\right) 
%\sum_{m=1}^{M}cst_m^{(t-1)}\gamma_m\\
%(\left\lbrace\!\mathbf{W}_{n}\!\right\rbrace,\left\lbrace\!\mathbf{\Theta}_n^v\!\right\rbrace)
\nonumber\\
-&\!\!\sum_{n=1}^N\frac{E_n^{'(t-1)}}{\alpha_n^p||\mathbf{h}_{n}\mathbf{h}_n^{\mathrm{H}}\mathbf{W}_n||^2\!+\!\|\mathbf{r}_n\|^2}+\Delta_0^{(t-1)}
%\left( \left\lbrace \mathbf{W}_n \right\rbrace,\left\lbrace\mathbf{\Theta}_n^r \right\rbrace\right)  
\nonumber\\
\mbox{s.t.}&\quad C3, C5, C6,\nonumber\\
&\quad C7: \sum_{n=1}^{N}c_{2,3}E_n^{(t-1)}x_n\le \ln(1\!-\!\bar{P}^D)\!+\!\sum_{n=1}^{N}\Delta_n^{(t-1)},  \nonumber
%: q_n^pQ_{sum}^d+q_n^pQ_{sum}^p> \left\| \mathbf{W}_n\right\| ^2,\forall n\nonumber\\
%&C2
%: q_n^pQ_{sum}^p=\alpha_n^p\left\| \mathbf{W}_n\right\| ^2,\forall n,\nonumber
\end{alignat}
where $ \mathbf{u}_n\!\!=\!\!\left\lbrace u_{n,1},\!\cdots\!,\!u_{n,M}\!\right\rbrace^{\!\mathrm{T}} $ is an auxiliary vector. 
$ x_n=\!\! \sqrt{Z^s\tau_s^pf_s }\!\left(\! \frac{\epsilon_s}{\alpha_n^p||\mathbf{h}_{n}\mathbf{h}_n^{\mathrm{H}}\mathbf{W}_n||^2+\|\mathbf{r}_n\|^2}\!-\!1\!\right)\! $ is the function of $ \left\lbrace\!\mathbf{W}_{n}\!\right\rbrace$ and $\left\lbrace\!\mathbf{\Theta}_n^{v}\!\right\rbrace $. $ E_m^{(t-1)}=\frac{\tau_m}{\ln2(1+\gamma_m^{(t-1)})}-\frac{c_{2,1}}{\sqrt{2\gamma_m^{(t-1)}(1+\gamma_m^{(t-1)})^3}}$ is a constant term based on $ \gamma_m^{(t-1)}$ obtained in the previous $ (t-1) $-th iteration. $ E_n^{(t-1)}=\frac{e^{-(x_n^{(t-1)})^2/2}}{\sqrt{2\pi}(1-Q(x_n^{(t-1)}))} $ and 
$ E_n^{'(t-1)}\!\!=\!\!c_{2,2}E_n^{(t-1)}\epsilon_s\sqrt{Z^s\tau_s^pf_s} $ are also constant terms based on $ x_n^{(t-1)} $ obtained in the previous $ (t\!-\!1) $-th iteration. $ \Delta_n^{(t-1)} $ and $ \Delta_0^{(t-1)} $ are also constant terms, particularly 
$  \Delta_n^{(t-1)}\!\!=\!\!E_n^{(t-1)}x_n^{(t-1)}\!-\!\tau_m\ln(1\!-\!Q(x_n^{(t-1)})) $ and
$ \Delta_0^{(t-1)}\!\!=\!\!\sum_{n=1}^{N}c_{2,1}\Delta_n^{(t-1)} \!+\!\sum_{n=1}^{N}E_n^{'(t-1)}/\epsilon_s\!\!+\!\!\sum_{m=1}^{M}(\Delta_{m,1}^{(t-1)}\!\!+\!\!\Delta_{m,2}^{(t-1)})\gamma_m^{(t-1)}$ wherein \addtolength{\topmargin}{0.05in}$ \Delta_{m,1}^{(t-1)}\!\!=\!\!\sum_{m=1}^{M}\tau_m\left( \log_2(1\!+\!\gamma_m^{(t-1)})\!\!- \!\!
\frac{\gamma_m^{(t-1)}}{\ln2(1+\gamma_m^{(t-1)})}
%\gamma_m^{(t-1)}/\ln2(1\!+\!\gamma_m^{(t-1)})
\right) $ and $ \Delta_{m,2}^{(t-1)}\!\!=\!\!\sum_{m=1}^{M}c_{2,1}\left( \frac{\gamma_m^{(t-1)}}{\sqrt{2\gamma_m^{(t-1)}(1\!+\!\gamma_m^{(t-1)})^3}}\!-\!\sqrt{\frac{2\gamma_m^{(t-1)}}{1\!+\!\gamma_m^{(t-1)}}} \right) $. $ c_{2,1}\!\!=\!\!Q^{-1}(\epsilon_c)\sqrt{\tau_m/\ln^22} $ and $ c_{2,2}\!\!=\!\!P^1\tau_c^eR_e $. 
%}
%$ \bar{C_8}=\ln(1-\bar{P}^D)+\sum_{n=1}^{N}x_n^{(t-1)}E_n^{(t-1)}-\ln({1-Q(x_n^{(t-1)})}) $.
%\textit{\textbf{Proof:}} 
The transformation of problem $ \mathbf{P2} $ 
%is mainly based on the first-order Taylor approximation, the logarithmic transformation, and the quadratic transformation (QT) methods by 
can refer to Appendix A in \cite{OUR-TWC-2}.

Given $ \left\lbrace \mathbf{W}_{\!n}\!\right\rbrace $ and $ \left\lbrace \bm{\Theta}_n^v\right\rbrace $, optimizing $ \mathbf{u}_n^\ast $ in $ \mathbf{P2} $ is recast as
\begin{alignat}{2}\label{p2.1}
\left( \mathbf{P2.1}\right): \max_{\mathbf{u}_n}&\quad \tilde{C}_O^{u}\\
=&\!\!\sum_{m=1}^{M}\!\!2u_{n,m}\!\sqrt{\!\sum_{n=1}^{N}\!\!E_m^{(\!t\!-\!1\!)}\!\alpha_n^d\!\left|\mathbf{f}_{n,m}^{\mathrm{H}}\!\mathbf{\Theta}_n^{c}\!\mathbf{G}_{n}\!\mathbf{w}\!_{n,m}\right|^2}\nonumber\\
-&\!\!\sum_{m=1}^{M}\!\!\!u_{n,m}^2\!\left( \sum_{n=1}^{N}\!\sum_{i\neq m}^{M}\!\!\alpha_n^d\!\left| \mathbf{f}_{n,m}^{\mathrm{H}}\!\mathbf{\Theta}_n^{c}\!\mathbf{G}_{n}\!\mathbf{w}_{n,i}\right| ^2\!\!\!+\!\!M\sigma^2_{m}\right) \nonumber
\end{alignat}
It's easy to get that $ \tilde{C}_O^{u} $ is concave over $ u_{n,m}, \forall m $. 
%in $\mathbf{P2.1} $. 
Thus, the optimal $ 
%\mathbf{u}_n^
u_{n,m}\ast $ can be obtained by solving $ \frac{\partial \tilde{C}_O^{u}}{\partial u_{n,m}}=0 $ as
%	\begin{equation}\label{optimal-u}
$ 	u_{n,m}^\ast=\frac{\sqrt{\!\sum_{n=1}^{N}\!E_m^{(t-1)}\!\alpha_n^d\left|\mathbf{f}_{n,m}^{\mathrm{H}}\mathbf{\Theta}_n^{c}\mathbf{G}_{n}\!\mathbf{w}\!_{n,m}\right|^2}}{\sum_{n=1}^{N}\!\sum_{i\neq m}^{M}\!\alpha_n^d\left| \mathbf{f}_{n,m}^{\mathrm{H}}\!\mathbf{\Theta}_n^{c}\!\mathbf{G}_{n}\!\mathbf{w}_{n,i}\right| ^2\!+\!M\sigma_m^2}, \forall m. $ 
%	\end{equation}
%	According to Proposition 3, the iterative optimizations of $ \left\lbrace\!\mathbf{W}_{n}\!\right\rbrace$ and $ \left\lbrace \bm{\Theta}_n^v\right\rbrace, v\in\left\lbrace c,s\right\rbrace  $ are detailed as follows. 

%\textcolor{red}{
%\textbf{\textit{Proposition 4:}} 
%\subsubsection{Optimization of $ \left\lbrace\mathbf{W}_{n}\right\rbrace $} 
Given  $ \mathbf{u}_n $ and $ \left\lbrace \bm{\Theta}_n^v\right\rbrace
%, v\in\left\lbrace c,s\right\rbrace  
$, the optimization of $ \left\lbrace\!\mathbf{W}_{n}\!\right\rbrace $ 
is recast as 
\begin{alignat}{2}\label{optimize-Wn}
\mathbf{(P2.2)}\!\!:\!
&\max_{\left\lbrace\!\!\mathbf{w}_{\!n,\!m}\!\!\right\rbrace} 
\tilde{C}_O^w\!\!=\!\!\!\!\sum_{m=1}^{M}\!\!2u_{n,m}\!\sqrt{\!\sum_{n\!=\!1}^{N}\!\!E_m^{(\!t\!-\!1\!)}\!\alpha_n^d\!\mathbf{w}_{n,m}^{\mathrm{H}}\!\bm{\Omega}_{n,m}^c\!\mathbf{w}_{n,m}}\\
%2u_{n,m}\sqrt{\sum_{n=1}^{N}\!\!cst_m^{(t-1)}\alpha_n^d\!\mathbf{w}_{n,m}^{\mathrm{H}}\bm{\Omega}_{n,m}^c\!\mathbf{w}_{n,m}}\\
%&+\sum_{i\neq m}^{M}2u_{n,i}\sqrt{\sum_{n=1}^{N}\!\!cst_i^{(t-1)}\alpha_n^d\!\mathbf{w}_{n,i}^{\mathrm{H}}\bm{\Omega}_{n,i}^c\!\mathbf{w}_{n,i}}\nonumber\\
%&-\sum_{m=1}^{M}u_{n,m}^2(\sum_{n=1}^{N}\sum_{i\neq m}^{M}\alpha_n^d\mathbf{w}_{\!n,i}^{\mathrm{H}}\bm{\Omega}_{n,m}^c\!\mathbf{w}_{\!n,i}\!+\!\!M\sigma_m^2)\nonumber\\
%&-u_{n,m}^2(\sum_{n=1}^{N}\sum_{i\neq m}^{M}\alpha_n^d\mathbf{w}_{\!n,i}^{\mathrm{H}}\bm{\Omega}_{n,m}^c\!\mathbf{w}_{\!n,i}\!+\!\!M\sigma_m^2)\nonumber\\
%&-\sum_{i\neq m}^{M}u_{n,i}^2(\sum_{n=1}^{N}\sum_{j\neq i,j \neq m}^{M}\!\!\!\alpha_n^d\mathbf{w}_{\!n,j}^{\mathrm{H}}\bm{\Omega}_{n,i}^c\!\mathbf{w}_{\!n,j}\!+\!\!M\sigma_i^2)\nonumber\\
\!\!-\!\!&\sum_{i\neq m}^{M}\!\!\!u_{n,i}^2(\!\sum_{n\!=\!1}^{N}\!\!\alpha_{\!n}^{\!d}\mathbf{w}_{\!n\!,m}^{\mathrm{H}}\bm{\Omega}_{n\!,i}^c\!\mathbf{w}_{\!n\!,m}\!)\!\!-\!\!\!\sum_{n\!=\!1}^N\!\!\frac{E_n^{'(t-1)}}{\alpha_{n}^{p}\mathbf{w}_{\!n\!,m}^{\mathrm{H}}\!\mathbf{H}_{n}\!\mathbf{w}_{\!n\!,m}\!\!+\!\!\|\mathbf{r}_{\!n}\!\|^2}
%+Ad_{i\neq m}
\nonumber\\
\!\!&\mbox{s.t.} \quad\!\!
%q_n^pQ_{sum}^p\!\!\le\!\!\!
C7, C3: \sum_{m=1}^{M}\!\|\mathbf{w}_{n,m}\|^2\!\le\! p_{tmax}, \!\forall n.\nonumber
%\\
%& C7,\nonumber
%\min\!\left\lbrace q_n^pQ_{sum},p_{tmax} \!\right\rbrace\!, 
\end{alignat}	
%where
%$ Ad_{i\neq m}=-u_{n,m}^2(\sum_{n=1}^{N}\sum_{i\neq m}^{M}\alpha_n^d\mathbf{w}_{\!n,i}^{\mathrm{H}}\bm{\Omega}_{n,m}^c\!\mathbf{w}_{\!n,i}\!+\!\!M\sigma_m^2)\!-\!\sum_{i\neq m}^{M}u_{n,i}^2(\sum_{n=1}^{N}\!\sum_{j\neq i,j \neq m}^{M}\!\alpha_n^d\mathbf{w}_{\!n,j}^{\mathrm{H}}\bm{\Omega}_{n,i}^c\!\mathbf{w}_{\!n,j}\!+\!M\sigma_i^2) $ is a constant term, in which 
$ \mathbf{H}_{n}\!\!=\!\!\mathbf{h}_{n}\mathbf{h}_n^{\mathrm{H}}\mathbf{h}_{n}\mathbf{h}_n^{\mathrm{H}} $;
$ \bm{\Omega}_{n,i}^c\!\!=\!\!(\mathbf{f}_{n,i}^{\mathrm{H}}\mathbf{\Theta}_n^{c}\mathbf{G}_{n}\!)^{\mathrm{H}}\mathbf{f}_{n,i}^{\mathrm{H}}\mathbf{\Theta}_n^{c}\!\mathbf{G}_{n}, \forall n, \forall i\!\!\neq \!\!m $.
%The problem $ \mathbf{P4.2} $ is obtained by omitting the constraint $ C8 $ in Eq. \eqref{p4}.
%This is because 
%
%the third term of $ \tilde{O}_w $ can be rewritten as  $-\sum_{n=1}^{N}(x_nE_n^{(t-1)}+cst_n^{(t-1)}/\epsilon_s)$  and increases with $ \mathbf{w}_{n,m} $. 
%In contrast, the $ \sum_{n=1}^{N}x_nE_n^{(t-1)} $ in $ C8 $ decreases with $ \mathbf{w}_{n,m} $. 
%
%As a result, 
The constraint $ C7 $ can be ignored since it is automatically satisfied when maximizing $ \tilde{C}_O^w $.
%the objective function by optimizing $ \mathbf{w}_{n,m} $.
Since \( \mathbf{H}_{n} \) is Hermitian and \( \mathbf{H}_{n} \succeq \mathbf{0} \), the optimal  $ \mathbf{w}_{n,m}^\ast $ can be found by solving a quadratically constrained quadratic problem (QCQP) with the convex constraint $ C3 $ through CVX tool\cite{OUR-STAR-RIS-Coop-ISAC}. 

The optimization of $ \left\lbrace \bm{\Theta} _n^v\right\rbrace, v\!\!\in\! \!\left\lbrace \!c,s\!\right\rbrace   $ can be equivalent to a joint optimization 
%of phase shift vector 
$ \bm{\phi}_n^v\!\!=\!\![e^{j\theta_{n,1}^v},\!\cdots\!,e^{j\theta_{n,L}^v}]^\mathrm{T}$ and 
%amplitude coefficient vector 
$ \bm{\beta}_n^v\!\!=\!\![\sqrt{\!\beta}_{n,1}^v,\!\cdots\!,\sqrt{\!\beta}_{n,L}^v]^\mathrm{T}$.
% v\in \left\lbrace \!c,s\!\right\rbrace$.
%The TCs/RCs vector of the STAR-RIS $ n, \forall n  $ can be rewritten as $\bm{\varphi} _n^v=\bm{\phi}_n^v\otimes \bm{\beta}_n^v $, $ v\in \left\lbrace c,s \right\rbrace  $, in which $ \bm{\phi}_n^v=[e^{j\theta_{n,1}^v},\cdots,e^{j\theta_{n,L}^v}]^\mathrm{T} $ and $ \bm{\beta}_n^v=[\sqrt{\beta}_{n,1}^v,\cdots, \sqrt{\beta}_{n,L}^v]^\mathrm{T}$. 
Furthermore, the optimization of $ \bm{\beta}_n^v
%, v\in \left\lbrace \!c,s\!\right\rbrace
$ equals to optimizing $ \bm{\beta}_n^c$, since $ \bm{\beta}_n^s\!\!=\!\!\mathbf{1}_L\!\!-\!\!\bm{\beta}_n^c $. 
Therefore, given $ \mathbf{u}_n $, $ \left\lbrace\mathbf{W}_{n}\right\rbrace $, $ \bm{\phi}_n^v $, the optimization of $ \left\lbrace \bm{\beta}_n^c\right\rbrace $ in $ \mathbf{P2} $ is recast as
\begin{alignat}{2}\label{p23}
\left( \mathbf{P2.3}\right): \quad&\max_{\left\lbrace \bm{\beta}_n^c\right\rbrace}  \quad \tilde{C}_O^{\beta}\\
=\!&\sum_{m=1}^{M}\!2u_{n,m}\sqrt{\sum_{n=1}^{N}\!E_m^{(\!t-1\!)}\!\alpha_n^dcst_{n,m}^{\phi _c}(\bm{\beta}_{n}^c)^{\mathrm{H}}\!\otimes\!\bm{\beta}_{n}^c}\nonumber\\
-\!&\!\sum_{m=1}^{M}\!\!u_{n,m}^2(\sum_{n=1}^{N}\!\sum_{i\neq m}^{M}\!\alpha_n^d(\bm{\beta}_{n}^c)^{\mathrm{H}}\!\otimes cst_{n,m,i}^{\phi _c}\!\otimes\bm{\beta}_{n}^c)
\nonumber\\
\!-\!\!&\!\sum_{n=1}^N\!\!\left(\!\alpha_n^pcst_{n}^{\phi _s}\!(\!L\!\!-\!\!\mathbf{1}\!_L^{\mathrm{T}}\bm{\beta}_{n}^c\!)\!\!(\mathbf{1}\!_L\!\!-\!\!\bm{\beta}_{n}^c\!)^{\!\mathrm{H}}\!\!\otimes\!\!(\mathbf{1}_{\!L}\!\!-\!\!\bm{\beta}_{n}^c)\!\!+\!\!\|\mathbf{r}_n\!\|^{\!2}\right) ^{\!-\!1}\nonumber\\
\mbox{s.t.}\quad &C5,\nonumber
\end{alignat}
where $cst_{n,m}^{\phi _c}=(\bm{\phi}_n^c)^{\mathrm{H}}\bm{\Delta}_{n,m}\bm{\phi}_n^c$ and $  cst_{n,m,i}^{\phi _c}=(\bm{\phi}_n^c)^{\mathrm{H}}\bm{\Delta}_{n,m,i}\bm{\phi}_n^c$ are constant terms when $ \bm{\phi}_n^c $ and $ \left\lbrace\!\mathbf{W}_{n}\!\right\rbrace $ are fixed. $ \bm{\Delta}_{n,m}=\mathrm{diag}(\mathbf{f}_{n,m})\mathbf{G}_n\mathbf{w}_{n,m}\mathbf{w}_{n,m}^{\mathrm{H}}\mathbf{G}_n^{\mathrm{H}}\mathrm{diag}(\mathbf{f}_{n,m}^{\mathrm{H}}) $ and  $\bm{\Delta}_{n,m,i}=\mathrm{diag}(\mathbf{f}_{n,m})\mathbf{G}_n\mathbf{w}_{n,i}\mathbf{w}_{n,i}^{\mathrm{H}}\mathbf{G}_n^{\mathrm{H}}\mathrm{diag}(\mathbf{f}_{n,m}^{\mathrm{H}})  $. 
$ cst_{n}^{\phi _s}=(\bm{\phi}_n^s)^{\mathrm{H}}\bm{\Pi}_{n,n}\bm{\phi}_n^s $ is constant term when $ \bm{\phi}_n^s $ and $ \left\lbrace\!\mathbf{W}_{n}\!\right\rbrace $ are fixed wherein $ \bm{\Pi}_{n,n}=\mathrm{diag}(\mathbf{g}_n)^{\mathrm{H}}\mathbf{G}_n\mathbf{W}_n\mathbf{W}_n^{\mathrm{H}}\mathbf{G}_n^{\mathrm{H}}\mathrm{diag}(\mathbf{g}_n)\mathrm{diag}(\mathbf{g}_n)^{\mathrm{H}}\mathbf{G}_n\mathbf{G}_n^{\mathrm{H}}\mathrm{diag}(\mathbf{g}_n)$.
$ \mathbf{P2.3} $ is a  multi-dimensional optimization problem with real variables that can be solved using particle swarm optimization (PSO) algorithm by referring to Algorithm 2 in \cite{OUR-TWC-2}. 

	Given  $ \mathbf{u}_n $, $ \left\lbrace\mathbf{W}_{n}\right\rbrace $, $ \left\lbrace \bm{\beta}_n^v\right\rbrace  $, and $ \left\lbrace \bm{\phi}_n^s\right\rbrace  $, the optimization of $ \left\lbrace \bm{\phi}_n^c\right\rbrace $ can be formulated as
\begin{alignat}{2}\label{optimize_phi_c}
\left( \mathbf{P2.4}\right): &\max_{\left\lbrace \bm{\phi}_n^c\right\rbrace}  \quad \tilde{C}_O^{\phi^c}\\
=&\sum_{m=1}^{M}\!\!2u_{n,m}\sqrt{\!\sum_{n=1}^{N}\!\!E_m^{(\!t-1\!)}\!\alpha_n^d\!(\bm{\beta}_{n}^c)^{\mathrm{H}}\!\!\otimes\!(\bm{\phi}_n^c)^{\mathrm{H}}\!\bm{\Delta}_{n,m}\bm{\phi}_n^c\!\!\otimes\!\bm{\beta}_{n}^c}\nonumber\\
-&\sum_{m=1}^{M}\!\!\!u_{n,m}^2(\sum_{n=1}^{N}\!\sum_{i\neq m}^{M}\!\!\alpha_n^d\!(\bm{\beta}_{n}^c)^{\mathrm{H}}\!\!\otimes\!(\bm{\phi}_n^c)^{\mathrm{H}}\!\bm{\Delta}_{n,m,i}\bm{\phi}_n^c\!\!\otimes\!\bm{\beta}_{n}^c)
%\left| \mathbf{f}_{n,m}^{\mathrm{H}}\!\mathbf{\Theta}_n^{c}\!\mathbf{G}_{n}\!\mathbf{w}_{n,i}\right| ^2\!
%\!\!+\!\!M\sigma^2_{m}
\nonumber\\
&\mbox{s.t.}\quad C6\nonumber.
%&\tag{\ref{p5}{a}}\label{p5a}
\end{alignat}
%where $ \bm{\Delta}_{n,m}=\mathrm{diag}(\mathbf{f}_{n,m})\mathbf{G}_n\mathbf{w}_{n,m}\mathbf{w}_{n,m}^{\mathrm{H}}\mathbf{G}_n^{\mathrm{H}}\mathrm{diag}(\mathbf{f}_{n,m}^{\mathrm{H}}) $ and  $\bm{\Delta}_{n,m,i}=\mathrm{diag}(\mathbf{f}_{n,m})\mathbf{G}_n\mathbf{w}_{n,i}\mathbf{w}_{n,i}^{\mathrm{H}}\mathbf{G}_n^{\mathrm{H}}\mathrm{diag}(\mathbf{f}_{n,m}^{\mathrm{H}})  $. 
It's easy to get that $ \tilde{C}_O^{\phi^c} $ is concave over $ \bm{\phi}_n^c, \forall n $, thus the optimal $ \left\lbrace (\bm{\phi}_n^c)^\ast\right\rbrace  $ can be obtained using CVX tool. Then, given $ \mathbf{u}_n $, $ \left\lbrace\mathbf{W}_{n}\right\rbrace $, $ \left\lbrace \bm{\beta}_n^v\right\rbrace  $, $ \left\lbrace \bm{\phi}_n^c\right\rbrace  $, optimizing $ \left\lbrace \bm{\phi}_n^s\right\rbrace $ is formulated as
\begin{alignat}{2}
\left( \mathbf{P2.5}\right): &\max_{\left\lbrace \bm{\phi}_n^s\right\rbrace} \quad
%\tilde{C}_O^{\phi^s} 
\label{p6}
%\\
%=
\!\!\!-\!\!\sum_{n\!=\!1}^N\!\!\left(\!\alpha_n^p\bar{\beta}_n^s(\bm{\beta}_{n}^s)^{\!\mathrm{H}}\!\!\otimes\!\!(\!\bm{\phi}_n^s\!)^{\!\mathrm{H}}\bm{\Pi}_{\!n\!,n}\bm{\phi}_n^s\!\!\otimes\!\bm{\beta}_{n}^s\!\!+\!\!\|\!\mathbf{r}_n\!\|^{\!2}\!\right) ^{\!-\!1}\nonumber\\
&\mbox{s.t.}\quad  C6,
%&\tag{\ref{p6}{c}}\label{p6c}
\end{alignat}
where $ \bar{\beta}_n^s=(\bm{\varphi} _n^s)^{\mathrm{H}}\bm{\varphi} _n^s=\sum_{l=1}^{L}\beta_{n,l}^s $.
%$ \bm{\Pi}_{n,n}=\mathrm{diag}(\mathbf{g}_n)^{\mathrm{H}}\mathbf{G}_n\mathbf{W}_n\mathbf{W}_n^{\mathrm{H}}\mathbf{G}_n^{\mathrm{H}}\mathrm{diag}(\mathbf{g}_n)\mathrm{diag}(\mathbf{g}_n)^{\mathrm{H}}\mathbf{G}_n\mathbf{G}_n^{\mathrm{H}}\mathrm{diag}(\mathbf{g}_n)$ is a fixed multiplier matrix given $ \mathbf{W}_n $.
The multi-dimensional complex-variable problem $ \mathbf{P2.5} $ can be solved using sequential rotation (SR) method by referring to Algorithm 1 in \cite{OUR-TWC-2}. 

\section{Simulation Results}

This section evaluates the performance of the SR-HMBC ISAC mechanism under the proposed C-SPT-MSS time frame structure by comparing it with benchmark mechanisms under the conventional fixed time frame structure and the C-SPT-SSS time frame structure that includes a single shared sub-frame within the entire C-SPT frame structure.

Specific simulation parameters are set as follows. ISAC BSs are uniformly distributed in a $50\times 50$ m$^2$ region, with each STAR-RIS at the edge.
% and ground users at the center.
Preliminarily, the number of ISAC BSs and communication users is $N = 3$ and $M = 3$, respectively. 
The channels $ \mathbf{g}_n$, $ \mathbf{f}_{n,m} $ experience both large-scale path loss $ A (\frac{d}{d_0})^{-\alpha} $ and small-scale fading that follows $ \mathcal{CN}(0,1) $. 
Specifically, $d$ is the propagation distance, $\alpha$ is the path-loss exponent, and $A\!=\!-30$ dB is the path loss at the reference distance $d_0=1$ m. The path-loss exponents of $ \mathbf{g}_{n}$ and $ \mathbf{f}_{n,m} $ are set as $ \alpha_{g}\!\!=\!3 $ and $ \alpha_{f}\!=\!\!2.8 $, respectively.
The channel between each ISAC BS $ n $ and STAR-RIS $ n $ follows Rician distribution as $\mathbf{G}_{n}=\sqrt{b}\mathbf{G}_{n}^{\textit{LoS}}+\sqrt{1-b}\mathbf{G}_{n}^{\textit{NLoS}}$, where $ b=0.8 $ denotes the Rician coefficient and $ \mathbf{G}_{n}^{\textit{LoS}} $ denotes the LoS component with $ \alpha_{G}\!=\!2.5 $. Each element in the non-LoS (NLoS) component $\mathbf{G}_{n}^{\textit{NLos}}$ follows $ \mathcal{CN}(0,1) $. 
%The durations of the ISAC period and the PC period are set as
$\tau_{sc}=\tau_{cd}= 1000$.  
Other parameters are $ \epsilon_c=10^{(-5)}$, $\bar{P}^D=0.8 $, $ \bar{P}^F=0.05 $, $ K=4$, $ p_{tmax}=25 $, and $ \sigma_I^2=\sigma_{m_n}^2=-110 $dBm.

\begin{figure}[tb]
	\centering
	\includegraphics[width=0.9\linewidth]{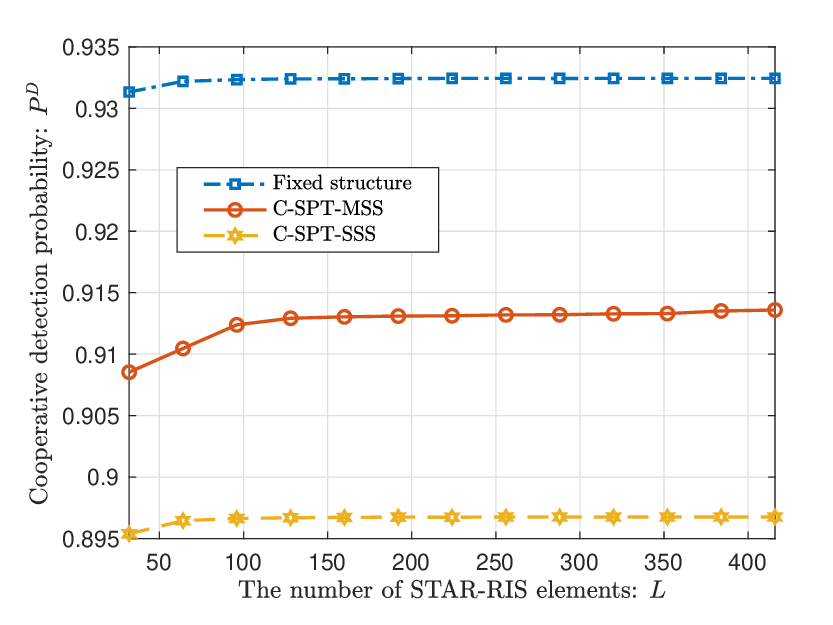}
	\caption{Cooperative detection probability vs. the number of STAR-RIS elements considering different SPT time frame structures.}
	\label{PD3_L}
\end{figure}

\begin{figure}[tb]
	\centering
	\includegraphics[width=0.9\linewidth]{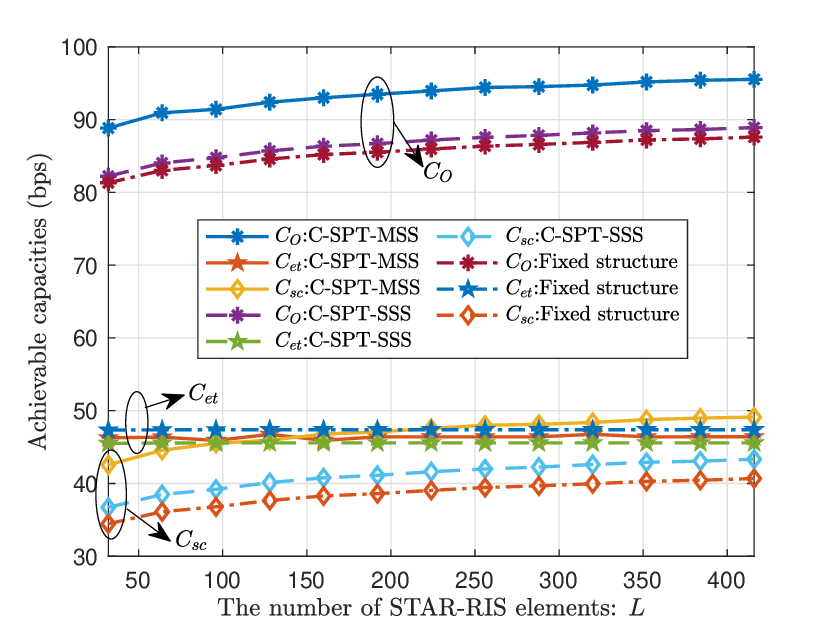}
	\caption{Achievable capacity vs. the number of STAR-RIS elements considering different SPT time frame structures.}
	\label{O3_L}
\end{figure}

Fig. \ref{PD3_L} and Fig. \ref{O3_L} illustrate the cooperative detection probability $ P^D $ and the achievable capacities changing with the number of RIS elements $ L $, under different SPT time frame structures. 
It's clear that $ P^D $ increases with the number of RIS elements under any time frame structure. 
The fixed frame structure achieves a higher $ P^D $ than the C-SPT-MSS and C-SPT-SSS frame structures. 
This is because the sensing blocklength in the fixed frame structure equals the number of sub-frames $Z$ times the pilot length $\tau_s^p$. By contrast, the sensing blocklength are $Z^s\tau_s^p$ and $\tau_s^p$ in the C-SPT-MSS and C-SPT-SSS structures, respectively. 
Although the proposed C-SPT-MSS structure achieves a lower $P^D$ than the C-SPT-SSS structure, it achieves a higher AGI-AC $C_O$ than both the C-SPT-SSS and fixed frame structures, as shown in Fig. \ref{O3_L}.

\begin{figure}[tb]
	\centering
	\includegraphics[width=0.9\linewidth]{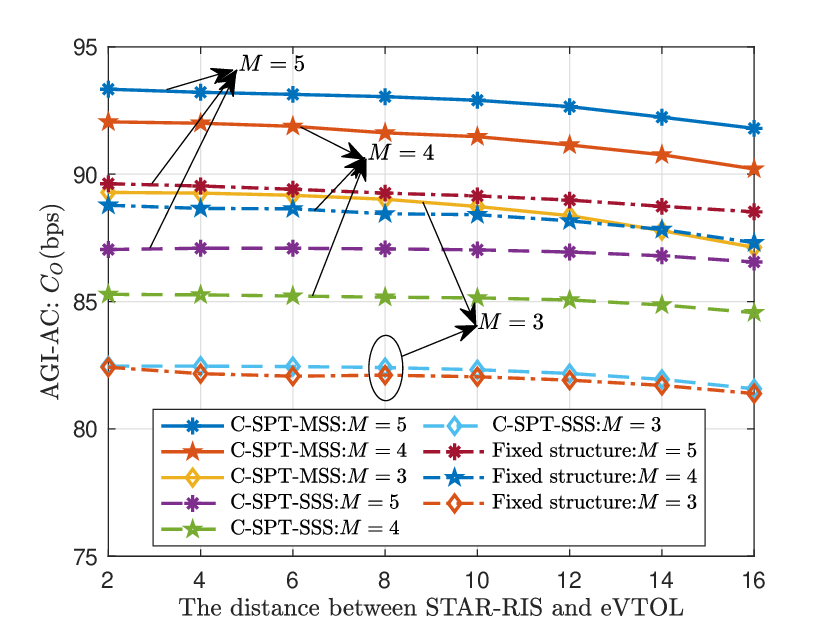}
	\caption{AGI-AC vs. distance between STAR-RIS and LAA considering different SPT time frame structures and different numbers of ISAC BSs.}
	\label{O_M345_dRBS}
\end{figure}

Specifically, in Fig. \ref{O3_L}, the fixed frame structure achieves a higher achievable capacity $ C_{et} $ for the LAA during the PC period. 
This result directly benefits from the higher $P^D$, as shown in Fig. \ref{PD3_L}. 
By contrast, the proposed C-SPT-MSS frame structure achieves a higher sum achievable capacity $ C_{sc} $ for ground users and a higher AGI-AC $ C_O $ from the systemic perspective than the C-SPT-SSS and fixed frame structures. 
This advantage mainly stems from jointly optimizing the number of shared sub-frames $ Z^S $ and the pilot blocklength $ \tau_s^p $, which improves the S\&C trade-off by maximizing air-ground integrated communication performance while ensuring satisfactory cooperative detection performance. Additionally, the SAC $ C_O $ increases with $ L $ under any frame structure, because more RIS elements improve both LAA detection accuracy and ground communication performance.

Fig. \ref{O_M345_dRBS} shows how the AGI-AC $ C_O $ changes with the distance between STAR-RIS and the LAA, under different frame structures and different numbers of cooperative ISAC BSs $ M $.
As shown in this figure, the AGI-AC $ C_O $ obtained under any considered frame structure increases with $ M $, demonstrating the benefit of cooperation among multiple ISAC BSs.
% in the SR-HMBC ISAC mechanism.
Additionally, $C_O$ decreases with the RIS-LAA distance under any frame structure.
This is because the much more severe path-loss fading experienced by the echo sensing signal
% received by ISAC BSs 
degrades cooperative detection performance, consequently reducing the achievable capacities of the LAA and the entire air-ground integrated system. 
Moreover, the proposed C-SPT-MSS frame structure outperforms the C-SPT-SSS and fixed frame structures in enhancing the AGI-AC $C_O$ for any given $M$. 
This advantage stems from the flexible and optimal allocation of S\&C blocklengths in the proposed C-SPT-MSS frame structure, contributing to enhanced S\&C performance trade-off.

\section{Conclusion}
This paper has designed an updated flexible composite short-packet transmission (SPT) time frame structure, regraded as C-SPT-MSS, for a STAR-RIS-assisted heterogeneous multi-BS cooperative (SR-HMBC) ISAC mechanism in low-altitude scenarios. 
%This newly designed flexible composite frame structure, regraded as C-SPT-MSS, can meet high-quality sensing requirements for high-mobility low-altitude aircraft (LAA) while adapting to the dynamic trade-off between sensing and communication (S\&C) performance. 
The air-ground integrated achievable capacity (AGI-AC) of the mechanism based on the proposed C-SPT-MSS structure was maximized by jointly optimizing the S\&C blocklength allocation and the active and passive beamforming of ISAC BSs and STAR-RISs.
%	We solved the optimization problem using a series of combined optimization methods, 
%	accounting for constraints on cooperative sensing performance as well as temporal, power, and spatial resource limitations.
Simulation results have shown that the proposed C-SPT-MSS structure achieved a better S\&C performance trade-off and thus a higher AGI-AC, compared to conventional SPT time frame structures.


\begin{thebibliography}{1}
\bibitem{01}
%Z. Wei, F. Liu, C. Masouros, N. Su, and A. P. Petropulu, ``Toward multifunctional 6G wireless networks: Integrating sensing, communication, and security," IEEE Commun. Mag., vol. 60, no. 4, pp. 65?71, Apr. 2022.
L. Lin, Y. Liu, L. Cao, J. Gao and T. Jiang, ``Low-Altitude Communication Networks Planning for Air Routes Coverage Based on Semi-Supervised GCN," IEEE Commun. Letters, vol. 29, no. 9, pp. 2178-2182, Sept. 2025.
\bibitem{03}
B. Hu et al., ``MADQN-Enhanced Computation Offloading and Resource Allocation for 6G Low-Altitude Economy Vehicular Networks," IEEE Transactions on Cognitive Communications and Networking, vol. 12, pp. 2603-2617, 2026.
%\bibitem{TongXinXB-ISAC}
%B. He, Y. Liu, J. Huo et al, ``Beamforming optimization in high-precision and low-overhead cell-free integrated communication and sensing network," Journal on Communications, vol. 47, no. 1, pp. 1-12, 2026. 
%\bibitem{CO-ISAC-ZS2}
%Z. Wei et al., ``Integrated Sensing and Communication Enabled Multiple Base Stations Cooperative Sensing Towards 6G," IEEE Network, vol. 38, no. 4, pp. 207-215, July 2024.
\bibitem{CO-ISAC-ZS1}
Z. Wei et al., ``Deep Cooperation in ISAC System: Resource, Node and Infrastructure Perspectives," IEEE Internet Things M., vol. 7, no. 6, pp. 118-125, Nov. 2024.
%\bibitem{CO-ISAC-ATC1}
%%C. Dou, N. Huang, Y. Wu, L. Qian, Z. Shi and T. Q. S. Quek, ``Integrated Sensing and Communication Enabled Multidevice Multitarget Cooperative Sensing: A Fairness-Aware Design," IEEE Internet of Things Journal, vol. 11, no. 17, pp. 29190-29201, Sept.1, 2024.
%D. P. M. Osorio, B. Barua, K. -L. Besser, H. Blue, P. Dass and P. Porambage, ``The Rise of Networked ISAC: Emerging Aspects and Challenges," IEEE Open Journal of the Communications Society, vol. 6, pp. 5072-5091, 2025.
\bibitem{CO-ISAC-ZS3}
%B. Lu et al., ``Deep-Learning-Based Multinode ISAC 4D Environmental Reconstruction With Uplink?Downlink Cooperation," IEEE Internet of Things Journal, vol. 11, no. 24, pp. 39512-39526, Dec.15, 2024.
K. Meng, C. Masouros, A. P. Petropulu and L. Hanzo, ``Cooperative ISAC Networks: Performance Analysis, Scaling Laws, and Optimization," IEEE Trans. Wirel. Commun., vol. 24, no. 2, pp. 877-892, Feb. 2025.
%\bibitem{MCS-ISAC}
%D. Wang et al., ``Mean Field Game-Based Waveform Precoding Design for Mobile Crowd Integrated Sensing, Communication, and Computation Systems," IEEE Trans. Wirel. Commun., vol. 23, no. 8, pp. 10430-10444, Aug. 2024.
%\bibitem{CO-ISAC-ZS4}
%Z. Wei et al., ``Symbol-Level Integrated Sensing and Communication Enabled Multiple Base Stations Cooperative Sensing," IEEE Trans. Veh. Technol., vol. 73, no. 1, pp. 724-738, Jan. 2024.
\bibitem{multi-node ISac2}
%W. Jiang, Z. Wei, F. Liu, Z. Feng and P. Zhang, ``Collaborative Precoding Design for Adjacent Integrated Sensing and Communication Base Stations," IEEE Internet Things J., vol. 11, no. 9, pp. 15059-15074,  May, 2024.
A. E. Bokhary, A. Amhaz, S. Sharafeddine and C. Assi, ``Multistatic ISAC for Improved Sensing Under Jamming Attacks: A Gradient-Based Meta-Learning Approach," IEEE Wirel. Commun. Letters, vol. 15, pp. 4240-4244, 2026.
\bibitem{STAR-RIS-REFERENCE1}
X. Mu, Y. Liu, L. Guo, J. Lin and R. Schober, ``Simultaneously Transmitting and Reflecting (STAR) RIS Aided Wireless Communications," IEEE Trans. Wirel. Commun., vol. 21, no. 5, pp. 3083-3098, May 2022.
\bibitem{STAR-RIS-Coop-ISAC1}
M. Umer, S. Basharat, S. A. Hassan, A. Mahmood and M. Gidlund, ``Transforming ISAC With STAR-RIS: Design, Challenges, and Opportunities," IEEE Network, vol. 39, no. 1, pp. 30-37, Jan. 2025.
\bibitem{STAR-RIS-Coop-ISAC2}
P. -C. Wu, L. -H. Shen, K. -T. Feng and C. -Y. Chan, ``Federated Reinforcement Learning for Multi-Dual-STAR-RIS Assisted DFRC-Enabled Multi-BS in ISAC Systems," IEEE International Conference on Communications (ICC), Denver, CO, USA, 2024, pp. 2986-2991.
\bibitem{OUR-STAR-RIS-Coop-ISAC}
X. Li, Q. Zhu, Y. Chen and Y. Yuan, ``Multi-BS Cooperative and Coordinated ISAC Mechanism With Assistance of STAR-RIS," IEEE Communications Letters, vol. 29, no. 12, pp. 2988-2992, Dec. 2025
\bibitem{6G-euRRLC}
C. -X. Wang et al., ``On the Road to 6G: Visions, Requirements, Key Technologies, and Testbeds," IEEE Communications Surveys \& Tutorials, vol. 25, no. 2, pp. 905-974, Secondquarter 2023.
\bibitem{ISAC-FBL1}
S. Ghosh, K. Singh, H. Jung, C. -P. Li and T. Q. Duong, ``On the Performance of Rate Splitting Multiple Access for ISAC in Device-to-Multi-Device IoT Communications," IEEE Transactions on Cognitive Communications and Networking, vol. 11, no. 1, pp. 333-348, Feb. 2025.
%\bibitem{ISAC-FBL3}
%X. Zhang and Q. Zhu, ``Integrated Sensing, Communications, and Powering for Statistical-QoS Provisioning Over 6G Massive-MIMO Mobile Networks Using FBC," IEEE International Conference on Communications (ICC), Denver, CO, USA, 2024, pp. 4149-4154.
%\bibitem{ISAC-FBL6}
%Z. Liu, X. Li and H. Zhang, ``Exploiting Active RIS for Covert Communication in mmWave ISAC with Finite Blocklength," IEEE 35th International Symposium on Personal, Indoor and Mobile Radio Communications (PIMRC), Valencia, Spain, 2024, pp. 1-6.
\bibitem{ISAC-FBL5}
H. Nikbakht, M. Wigger, S. Shamai and H. V. Poor, ``Integrated Sensing and Communication in the Finite Blocklength Regime," IEEE International Symposium on Information Theory (ISIT), Athens, Greece, 2024, pp. 2790-2795.
%\bibitem{ISAC-FBL4}
%X. Shen, N. Zhao and Y. Shen, ``On the Performance Tradeoff of an ISAC System with Finite Blocklength," IEEE International Conference on Communications (ICC), Rome, Italy, 2023, pp. 4628-4633, doi: 10.1109/ICC45041.2023.10278627.
\bibitem{ISAC-FBL0}
J. Singh, B. Naveen, S. Srivastava, A. K. Jagannatham and L. Hanzo, ``Pareto Optimal Hybrid Beamforming for Short-Packet Millimeter-Wave Integrated Sensing and Communication," IEEE Trans. Commun., vol. 73, no. 6, pp. 4570-4585, June 2025.
\bibitem{ISAC-FBL2}
Z. Liu, Y. Hu, Y. Zhu and A. Schmeink, ``Dual-Task-Oriented Resource Allocation for Integrated Sensing and Communication," 2024 19th International Symposium on Wireless Communication Systems (ISWCS), Rio de Janeiro, Brazil, 2024, pp. 1-6.
%\bibitem{MULTI-SUB-FRAME}
%S. Schiessl, H. Al-Zubaidy, M. Skoglund and J. Gross, ``Delay Performance of Wireless Communications With Imperfect CSI and Finite-Length Coding," IEEE Trans. Commun., vol. 66, no. 12, pp. 6527-6541, Dec. 2018.
\bibitem{MULTI-SUB-FRAME2}
S. Schiessl, J. Gross, M. Skoglund and G. Caire, "Delay Performance of the Multiuser MISO Downlink Under Imperfect CSI and Finite-Length Coding," IEEE Journal on Selected Areas in Communications, vol. 37, no. 4, pp. 765-779, April 2019.
\bibitem{OUR-TWC-2}
X. Li, Q. Zhu, Y. Chen, C. Assi and Y. Yuan, ``STAR-RIS-Assisted Heterogeneous Cooperative ISAC Mechanism in the Finite Blocklength Regime," IEEE Trans. Wirel. Commun., vol. 25, pp. 13528-13542, 2026.
\bibitem{CLT1}
F. Dong, F. Liu, Y. Cui, W. Wang, K. Han and Z. Wang, ``Sensing as a Service in 6G Perceptive Networks: A Unified Framework for ISAC Resource Allocation," IEEE Trans. Wirel. Commun., vol. 22, no. 5, pp. 3522-3536, May 2023.
%\bibitem{Neyman}
%S. M. Kay, ``Fundamentals of Statistical Signal Processing: Detection Theory", vol. 2. Englewood Cliffs, NJ, USA: Prentice-Hall, 1993.
%\bibitem{OR}
%X. Li, H. Wang, Y. Chen and S. Sheng, ``Joint Resource Allocation and Reflecting Precoding Design for RIS-Assisted ISAC Systems," IEEE Wirel. Commun. Lett., vol. 13, no. 4, pp. 1193-1197, April 2024.
%\bibitem{OUR-TWC}
%X. Li, Q. Zhu, Y. Chen, C. Assi and Y. Yuan, ``Sensing for Communication: RIS-Assisted ISAC Coordination Gain Enhancement With Imperfect CSI," IEEE Trans. Wirel. Commun., vol. 24, no. 10, pp. 8145-8161, Oct. 2025.
%\bibitem{FBL1}
%S. Schiessl, J. Gross, M. Skoglund and G. Caire, ``Delay Performance of the Multiuser MISO Downlink Under Imperfect CSI and Finite-Length Coding," IEEE J. Sel. Areas Commun., vol. 37, no. 4, pp. 765-779, April 2019.
\bibitem{FBL2}
Y. Polyanskiy, H. V. Poor and S. Verdu, ``Channel Coding Rate in the Finite Blocklength Regime," IEEE Trans. Inf. Theory, vol. 56, no. 5, pp. 2307-2359, May 2010.
\end{thebibliography}
\end{document}